\documentclass[
twocolumn,
superscriptaddress,
nofootinbib,
 amsmath,amssymb,
aps,
pra,
floatfix,
]{revtex4-2}

\usepackage{graphicx}
\usepackage{hyperref}
\hypersetup{
	colorlinks=true,
	linkcolor=blue,
	citecolor=blue}
\usepackage{natbib}

\newcommand{\be}{\begin{equation}}
\newcommand{\ee}{\end{equation}}
\newcommand{\bea}{\begin{subequations}\begin{eqnarray}}
\newcommand{\eea}{\end{eqnarray}\end{subequations}}
\newcommand{\beawo}{\begin{eqnarray}}
\newcommand{\eeawo}{\end{eqnarray}}

\newcommand{\w}{\omega}
\newcommand{\wk}{\omega_{\frac{\kappa}{2}}}
\newcommand{\wo}{\omega_\Omega}

\newcommand{\ORNL}{Quantum Science Center, Oak Ridge National Laboratory, Oak Ridge, TN 37831, USA}

\begin{document}

\title{Tunable Optomechanical Force Sensor at the Fundamental Sensitivity Limit}

\author{Timothy S. Woodworth}
\affiliation{\ORNL}
\author{Jared R. Newton}
\affiliation{\ORNL}
\affiliation{Department of Physics and Astronomy, Purdue University, West Lafayette, IN 47907, USA}
\author{Alberto M. Marino}
\email{marinoa@ornl.gov}
\affiliation{\ORNL}

\date{\today}

\begin{abstract}
Optomechanical devices can serve as ultra-sensitive force sensors, making them ideal for applications ranging from fundamental physics to navigation and geodesy that require precise measurement of gravity, magnetic fields, or acceleration. Due to their resonant nature, the most sensitive spectral region of these devices lies within a narrow band around their resonance frequency. Using classical light as the readout, these sensors achieve the fundamental limit in sensitivity, also known as the dissipative quantum limit, at a specific frequency. Thus, quantum light cannot further enhance the sensitivity of these devices at their resonance frequency. Instead, we show that quantum squeezed states, when used as the readout, can continuously shift the frequency at which the optomechanical force sensor can reach its fundamental sensitivity limit. The range of the frequency shift can be several times the mechanical decay rate, increases with squeezing, and is slightly asymmetric around the mechanical resonance frequency.
\end{abstract}

\maketitle

\section{Introduction\label{Sec:Intro}}

Optomechanical force sensors transduce forces applied to a mechanical system into a signal that can be readout via an optical field. The resulting signal strength depends on the optomechanical coupling rate, which depends on the power of the optical state of light used for the readout. Squeezed states of light have been shown to enhance the sensitivity of optomechanical force sensors~\cite{SQZenhance_Lee2022, SQZenhance_Mahana2026} for use in magnetometry~\cite{SQZenhance_Li2018}, gravimetry~\cite{Gravity_Armata2017, Gravity_Qvarfort2021, Gravity_Tang2025}, and accelerometers~\cite{Accel_Krause2012, Accel_Cervantes2014, Accel_Chowdhury2023}. This is due to squeezed states being generated at high optical powers, allowing for large optomechanical coupling rates as well as enhanced sensitivity.

The sensing configuration we consider consists of a membrane, acting as a mirror, in a cavity. When a small force is applied to the membrane, the membrane moves and changes the length of the cavity without affecting the amplitude of the readout light. This, in turn, slightly changes the resonance frequency of the cavity and causes a phase shift in the output light that can be monitored via measurements of its phase quadrature. 

The most sensitive frequency region of an optomechanical force sensor is over a narrow band around the resonance frequency of the membrane. At the resonance frequency, force sensors achieve the fundamental limit in sensitivity, know as the dissipative quantum limit (DQL)~\cite{DQL_Khalili2021}, and cannot be further improved by the application of quantum light. Here, we show that a benefit of squeezed light is the ability to shift, continuously, this most sensitive frequency region away from the mechanical resonance frequency while still remaining at the DQL. 

This tunability benefits measurements where the largest signals are near, but not at, the mechanical resonance, such as in atomic force microscopy~\cite{AFM_Martin1987, AFM_Albrecht1991, AFM_Fukuma2006,  AFM_Kobyashi2006,  AFM_Kobayashi2009, AFM_Umeda2025, AFM_Umeda2026}, and may be a path to enhance these sensors. Our technique is also beneficial when detecting weak monochromatic signals, such as those from ultralight dark matter~\cite{ULDM_Carney2021, ULDM_Manley2021, ULDM_Amaral2024, ULDM_Chowdhury2026} where the exact frequency is unknown, or, alternatively, signals with slowly varying frequencies that need to be tracked. Other methods to shift the resonance frequency of a mechanical system rely on applying strain, which also changes other properties such as the mechanical decay rate or creating a non-linear backbone curve to the response~\cite{Strain_Kozinsky2006, Strain_Verbridge2007, Strain_Rieger2012, Strain_Lee2018}. Doing so with squeezed light will not change the properties of the mechanical system and thus will not change measurement calibrations based on the membrane. 

The next section covers the basics of the optomechanical force sensing configuration we consider. This includes the Hamiltonians and the force power spectral density (PSD) for these sensors. Section~\ref{Sect:ForcePSDoptimization}, introduces the minimum uncertainty limits for our force sensor and how the use of squeezed states of light affect the force PSD. The main results are presented in Sec.~\ref{Sect:EffResShift}, where we demonstrate that squeezed light can be used to shift the frequency at which the force PSD while still operating at the DQL. This effectively makes the system act as a tunable optomechanical force sensor.

\section{Background\label{Sec:Background}}	
As shown in Fig.~\ref{Fig:Cavity}, we consider either a single or dual triangular cavity in which one mirror is the membrane that is sensitive to external forces and is the critical component of the force sensor. For the dual cavity, the membrane is shared between the two cavities but does not allow light from one cavity to be coupled into the other. This can be achieved through optical resonance frequency differences between the two cavities or a highly reflective membrane. For the single cavity we consider only one input and one output port and for the dual cavity the additional input and output ports are mirrored on the other side. As a force is applied, the signals from the two output ports of the dual cavity are anti-correlated, as one cavity length increases as the other decreases with membrane displacement. Therefore, we utilize a phase difference measurement when considering the dual cavity to produce the largest signal and best comparison with the single cavity case. When discussing measurements, as most of our results are the same for both the single and dual cavity, we default to the single cavity. We denote the dual cavity measurement by adding `(difference)' to the end of the measured quadrature, \emph{i.e.}, `phase (difference) measurement' for the phase measurement of the single cavity and the phase difference measurement of the dual cavity.

For the input cavity fields, we consider optical states in the bright limit where the states are highly displaced compared to their uncertainty in phase space. The Hamiltonian of the system we consider consists of the cavity, coupled light, and the membrane. In the steady state, this enables the use of linearized Hamiltonians, which in the rotating frame take the form~\cite{Book_Bowen2016},
\begin{subequations}\label{Eq:Hamiltonians}
\begin{eqnarray}
\hat H^\text{lin}_\text{Single}&=&\frac{\hbar\Delta}{2}\left(\hat X^2+\hat Y^2\right)\notag\\
&&+\frac{\hbar\Omega}{2}\left(\hat Q^2+\hat P^2\right)
+2\hbar g\hat X\hat Q\\
\hat H^\text{lin}_\text{Dual}&=&\frac{\hbar\Delta_1}{2}\left(\hat X_1^2+\hat Y_1^2\right)+\frac{\hbar\Delta_2}{2}\left(\hat X_2^2+\hat Y_2^2\right)\notag\\
&&+\frac{\hbar\Omega}{2}\left(\hat Q^2+\hat P^2\right)+2\hbar\left(g_1\hat X_1-g_2\hat X_2\right)\hat Q\notag\\\label{Eq:DualLinHamil}
\eea
where $\hbar$ is the reduced Planck's constant; the index subscripts denote the optical mode inside of the corresponding cavity and is dropped when there is only one cavity and mode; $\hat X_i$ and $\hat Y_i$ are the amplitude and phase quadratures, respectively; $\hat Q$ and $\hat P$ are the unitless position and momentum operators, respectively, for the membrane; $\Delta_i$ is the detuning of optical mode $i$ from the resonance frequency of the $i$-th cavity; $\Omega$ is the resonance frequency of the membrane; and $g_i=g_0^{(i)}|\alpha_i|$ is the optomechanical coupling rate between the membrane and the $i$-th mode. The optomechanical coupling depends on the single photon coupling rate, $g_0^{(i)}$, which is amplified by the magnitude of the displacement $\alpha_i$ of the field inside the corresponding cavity.  In the bright limit, the number of photons inside of either of the cavities is given by $|\alpha_i|^2$. We should note that $\alpha$ is the displacement for both the coherent and squeezed states. In App.~\ref{App:TwoModesLinHamiltonian}, we show that there are no phase dependent terms that arise from using two optical modes for the dual cavity Hamiltonian.

\begin{figure}
\includegraphics{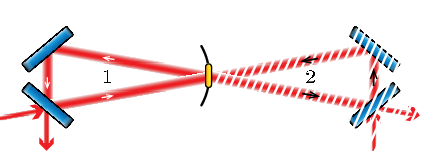}
\caption{The cavity configurations we consider consist of either a single or dual triangular cavity. One of the mirrors in the triangular cavities is a movable membrane that is sensitive to external forces. This mirror is shared in the dual cavity and light is reflected from both sides of it. The top mirrors and the membrane are assumed to have perfect reflection and only the lower mirrors allow light to couple into and out of the cavities. For the dual cavity, the input into the second cavity is such that the reflections off of the membrane from both sides are in opposite directions. \label{Fig:Cavity}}
\end{figure}

The force power spectral density (PSD) gives a measure of the uncertainty in force as a function of frequency in the absence of a signal, can then be found using the quantum Langevin equations~\cite{Book_Bowen2016}. These equations determine the equations of motion for, in this case, the optical and mechanical quadratures when the system is coupled to a bath. The bath includes the thermal reservoir that the oscillations of the mechanical membrane decay into and the external optical fields that couple into and out of the cavities. The equations of motion are Fourier transformed into frequency space and used to calculate the force PSD. Here, we will ignore the thermal contributions of the membrane due to the mechanical bath and focus only on the contributions to the force uncertainty due to the readout noise of the phase (difference) measurements and back-action noise. The contribution of the thermal noise would add in quadrature with the noise sources being considered and would lead to a reduction of the force sensitivity, but would not change the results presented in Sect.~\ref{Sect:EffResShift}. 

For the single and dual cavity force PSD, we consider optical states with frequencies at the optical resonance of the cavities, $\Delta_i=0$. Thus, for the remainder of this paper, resonance will refer to the mechanical resonance of the membrane. At an analysis frequency $\w$, the force PSD of the cavities are given by~\cite{Book_Bowen2016, Cgroup_Lee2025, SQZenhance_Mahana2026},
\begin{subequations}\label{eqn:RawDualForcePSD}
\begin{eqnarray}
S_{Ful}^\text{Single}(\w)&=&\underbrace{\frac{1+\wk^2}{8\Gamma^2|\chi(\w)|^2C}S_{YY}}_\text{Readout}+\underbrace{\frac{2C}{1+\wk^2}S_{XX}}_\text{Back-action}\notag\\&&+\underbrace{\frac{\Gamma\chi_R(\w)}{\Gamma^2|\chi(\w)|^2}S_{XY}}_\text{Cross Term}\\
S_{Ful}^\text{Dual}(\w)&=&\frac{1+\wk^2}{32\Gamma^2|\chi(\w)|^2C}S_{Y_-Y_-}+\frac{2C}{1+\wk^2}S_{X_-X_-}\notag\\&&-\frac{\Gamma\chi_R(\w)}{\Gamma^2|\chi(\w)|^2}S_{X_1Y_2},
\eea
where $\w_A=\omega/A$ is the analysis frequency normalized to a given parameter $A$, such as half the cavity coupling rate ($\kappa$) or the mechanical resonance; $\Gamma$ is the mechanical decay rate of the membrane; $C=\frac{4g^2}{\kappa\Gamma}$ is the cooperativity between the optical and mechanical modes and is assumed to be equal for both cavities in the dual cavity setup; 
\be
\chi(\w)=\frac{1}{\Gamma}\cdot\frac{Q(1-\wo^2)+i\wo}{Q^2(1-\wo^2)^2+\wo^2}
\ee
is the mechanical susceptibility of the membrane with $\chi_R(\w)$ the real part; $Q=\Omega/\Gamma$ is the quality factor of the membrane; and
\be
S_{Ful}=S_{F_\text{det}F_\text{det}}/2\hbar m\Gamma\Omega\label{Eq:PSDUnitlessDef}
\ee
is the unitless force PSD with $S_{F_\text{det}F_\text{det}}$ the force PSD of the system ignoring any thermal contributions. The optical quadrature spectrum terms, the $S_{IJ}$ parameters on the right hand side Eqs.~\eqref{eqn:RawDualForcePSD}, of the force PSD are of the input modes into the cavity, see App.~\ref{App:QuadNoise}, and the $Y_-$ and $X_-$ subscripts correspond to the difference quadratures, $Y_1-Y_2$ and $X_1-X_2$, respectively, for the dual cavity. These difference quadratures are the reason why the cross term for the dual cavity has a different sign than the one for the single cavity, see App.~\ref{App:QuadNoise}. 

In Eqs.~\eqref{eqn:RawDualForcePSD}, the first term in both equations is the readout noise that decreases with optical power, given that $C\propto|\alpha|^2$, and reduced phase (difference) noise. The second term in each equation is the back-action noise contribution that increases with optical power but decreases with reduced amplitude (difference) noise. Thus, via the optical field, the force PSD is dependent on both the number of photons in the cavity and the noise properties of the state of light used to readout the sensor. We assume that the optical field quadrature spectra are spectrally flat such that we can treat them as constant in frequency. Here, we consider the single mode squeezed state (SMSS) in the single cavity and the two mode squeezed state (TMSS) in the dual cavity. The correlations between quadratures that are made possible by these states give rise to the third term in Eqs.~\eqref{eqn:RawDualForcePSD} that depends on the cross quadrature PSD. There are additional possible correlations for the dual cavity case, such as $S_{X_1Y_1}$, but they have a null value for the optical states considered here. As discussed in the next section, these states, due to the non-zero cross correlation terms, lead to the known quantum enhanced force PSD~\cite{Book_Bowen2016, Cgroup_Lee2025, SQZenhance_Mahana2026} at analysis frequencies away from resonance.

\section{Force PSD Optimization}
\label{Sect:ForcePSDoptimization}
Since the readout noise of the force PSD is inversely proportional to the coopertivity while the back-action is the term proportional to it, there exist an optimal optical power that minimizes the force PSD and balances the two noise terms. The optimal optical power leads to an optimal coopertivity given by 
\begin{subequations}
\label{Eqns:coopertivities}
\begin{eqnarray}
C_\text{opt}^\text{Single}&=&\frac{1+\wk^2}{4\Gamma|\chi(\w)|}\sqrt{\frac{S_{YY}}{S_{XX}}}\\
C_\text{opt}^\text{Dual}&=&\frac{1+\wk^2}{8\Gamma|\chi(\w)|}\sqrt{\frac{S_{Y_-Y_-}}{S_{X_-X_-}}}.
\eea
As can be seen, the optimal coopertivity for the TMSS in the dual cavity is half of that of the SMSS in the single cavity. However, the total coopertivity from each half of the dual cavity, and therefore the total number of photons interacting with the membrane, is the same as that of the single cavity. Thus, if the total optical power that can be utilized for a real force sensor is limited by the damage threshold of each side of the membrane, \emph{e.g.} a reflective coating, and not the membrane itself, then using the dual cavity and TMSS would increase the total optical power that can be used. 

Using the optimal coopertivity for a frequency $\nu$, referred to here as the power optimized frequency, gives the force PSD
\beawo
S_{Ful}(\w|\nu)&=&\left(\frac{1+\wk^2}{1+\nu^2_\frac{\kappa}{2}}\cdot\frac{\Gamma^2|\chi(\nu)|^2}{\Gamma^2|\chi(\w)|^2}+\frac{1+\nu^2_\frac{\kappa}{2}}{1+\wk^2}\right)\notag\\
&&\qquad\qquad\qquad\times\frac{\sqrt{1+\sin^2(\theta)\sinh^2(2s)}}{4\Gamma|\chi(\nu)|}\notag\\
&&\pm\frac{1}{2}\frac{\Gamma\chi_R(\w)}{\Gamma^2|\chi(\w)|^2}\sin(\theta)\sinh(2s).\label{Eq:SpectrumAroundNu}
\eeawo
The force PSD is the same for both the SMSS and TMSS, up to a sign difference of the cross term (last term on the right hand side of Eq.~\eqref{Eq:SpectrumAroundNu}), and therefore any quantum enhancement is the same for either state of light for a corresponding squeezing angle.

\subsection{Sensitivity Limits}
\label{SubSect:SensitivityLimits}
As the optimal coopertivity is frequency dependent, it is not possible to optimize for all frequencies at the same time in practice. To do so would require a different displacement, at the carrier frequency of the optical state, for each analysis frequency. However, in order to better illustrate the degree of quantum enhancement that can be achieved with squeezed states, let us set a lower limit for the force PSD by, non-physically, optimizing the coopertivity for all analysis frequencies of the force spectrum. Setting the power optimized frequency to the analysis frequency, $\nu=\w$, we have, as shown in Fig.~\ref{Fig:Bounds}, a limit for the force PSD of, 
\beawo
S_{Ful}\ge S_{Ful}^{C_\text{opt}}&=&S_{Ful}^\text{SQL}\sqrt{1+\sin^2(\theta)\sinh^2(2s)}\notag\\
&&\pm\frac{1}{2}\frac{\Gamma\chi_R(\w)}{\Gamma^2|\chi(\w)|^2}\sin(\theta)\sinh(2s)\label{Eqn:SqzL}
\eeawo
where $S_{Ful}^\text{SQL}=(2\Gamma|\chi(\w)|)^{-1}$ is the standard quantum limit (SQL) for a single or dual cavity using a classical coherent state, shown as the solid blue line in Fig.~\ref{Fig:Bounds}, as both cavity configurations have the same SQL. We set two different limits for the squeezed states as the real part of the susceptibility, $\chi_R$, changes sign depending on whether the frequency, $\omega$, is above or below the mechanical resonance, as highlighted at the top of Fig.~\ref{Fig:Bounds}, and therefore the cross term does as well. Due to this, setting $\sin(\theta)=\pm1$ maximizes the magnitude of the cross term and optimally reduces the force PSD below the SQL while also increasing it above the SQL elsewhere. This creates the squeezing limit (SqzL) shown in Fig.~\ref{Fig:Bounds} as the dotted red and dashed yellow lines that crossover at the resonance frequency. Therefore, the optimal squeezing angle depends on the power optimized frequency. Setting the squeezing angle such that $\sin(\theta)=0$ reduces Eq.~\eqref{Eqn:SqzL} to the SQL. At this squeezing angle, the squeezed states have the same lower limit to force sensing as the classical coherent state, though with different optical power requirements as discussed below.

A third limit we consider, shown in black in Fig.~\ref{Fig:Bounds}, is the DQL where $S_{Ful}^\text{DQL}=\frac{1}{2}\wo$~\cite{DQL_Khalili2021}. This is a more fundamental sensitivity limit than the SQL, one that cannot be overcome. The DQL results from the maximum amount of information that can be extracted from the system and is given by the imaginary, dissipative, part of the mechanical susceptibility. Working at the mechanical resonance using classical coherent states can lead to sensitivities that reach the DQL due to the real part of the mechanical susceptibility being equal to zero at that frequency. As can be seen in the inset of Fig.~\ref{Fig:Bounds}, the SqzL is not at the DQL at the mechanical resonance. This is due to the cross term of the SqzL being zero, due to $\chi_R=0$, and squeezing leading to excess noise in the force PSD at the mechanical resonance frequency, see the first term in Eq.~\eqref{Eqn:SqzL}. The frequency at which the SqzL does reach the DQL is shifted and in Sec.~\ref{Sect:EffResShift} we discuss how we can control this shift, which represents the main result of this paper.

\begin{figure}
\includegraphics{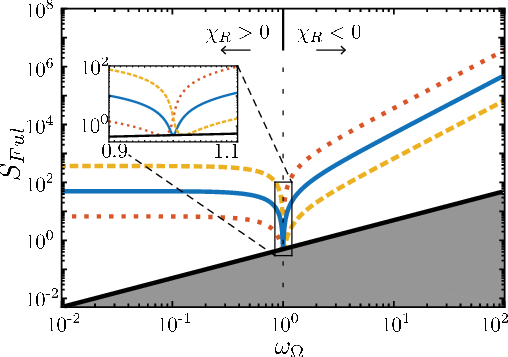}
\centering
\caption{Unitless force spectral limit for a membrane with $Q=100$ as a function of the analysis frequency normalized by the mechanical resonance. The classical SQL is given by the solid blue line while the quantum SqzL, for $s=1$, is given by the dotted red line and dashed yellow line for either low or high frequency noise reduction, respectively. The two limits are due to the sign of $\chi_R$ changing at the mechanical resonance frequency and can be switched between them through the proper selection of the squeezing angle. The lower solid black line is the DQL, the fundamental minimum force PSD. The inset shows that the minimum force PSD of the SqzL is not at the mechanical resonance but shifted away while still at the DQL. 
\label{Fig:Bounds}}
\end{figure}

Using a squeezed state, the optical power needed to reach the SqzL when $\sin(\theta)=\pm1$, is the same as the optical power needed, at each frequency, to reach the SQL when using a coherent state. Looking at the optimal coopertivity, see Eqs.~\eqref{Eqns:coopertivities}, the optical quadrature noises, phase (difference) and amplitude (difference), for the single (dual) cavity are equal when $\sin(\theta)=\pm1$, see App.~\ref{App:QuadNoise}. As $S_{YY}=S_{XX}$ and $S_{Y_-Y_-}=S_{X_-X_-}$ is always true for the coherent state, the optimal coopertivity of the squeezed states at the SqzL and the coherent state at the SQL is the same, \emph{i.e.,} both require the same optical power. When $\sin(\theta)=0$ and the cross term between the quadratures is zero, the force PSD limit is at the SQL. But, for cases in which the phase (difference) quadrature noise is squeezed, the power requirements are reduced by $e^{-2s}$, as shown by Lee, \emph{et. al.}~\cite{Cgroup_Lee2025}. Thus, when working away from resonance, there is a trade-off between squeezing for reduced power requirements or more sensitivity that can be selected by rotating the squeezing angle. 

Amplitude (difference) squeezing also gives $\sin(\theta)=0$ and one would assume reducing the back-action noise would enhance the force sensitivity. However, the force PSD limit is still at the SQL in this case. This is due to the back-action noise reduction being at the expense of increased readout noise. Thus, to reach the SQL, more photons are used in the measurement due to the reduced back-action from reduced amplitude (difference) noise, but those additional photons are required to reduce the readout noise to compensate for the additional phase (difference) noise, see Eqs.~\eqref{eqn:RawDualForcePSD}. This leads to $e^{2s}$ more photons being needed to reach the SQL at a given power optimized frequency, $\nu$. This is the opposite as to what occurs with phase (difference) squeezing discussed above.

For experimentally achievable levels of squeezing~\cite{SQZlevels_Vahlbruch2016, SQZlevels_Ha2026}, the SqzL approximately reduces the force spectral limit by the amount of quadrature squeezing, $e^{-2s}$ when $2s<\ln(Q)$~\cite{Cgroup_Lee2025}. However, in the limit of very large squeezing, the SqzL becomes worse than the SQL. The reduction of sensitivity occurs first on resonance, as shown in the inset of Fig.~\ref{Fig:Bounds}, and expands outwards from resonance as the squeezing increases. This is due to the cross term of the force PSD, see Eq.~\eqref{Eq:SpectrumAroundNu}, no longer being able to overcome the increased readout and back-action noise. Once the SqzL has sufficient squeezing to reach the DQL at a given frequency, as will be discussed in more detail in the next section, further increases to squeezing reduces the sensitivity enhancement at that frequency, rapidly reducing it to worse than the SQL. As squeezing increases, the frequency at which the SqzL is at the DQL moves farther from resonance. In the high squeezing limit, setting $\sin(\theta)$ such that the cross term is always negative and $|\sin(\theta)|=1$, the force PSD reduces to
\be
 S_{Ful}^{C_\text{opt}}\underset{s\gg0}{\approx}\frac{\Gamma\left(\sqrt{\chi_R^2+\chi_I^2}-\chi_R\right)}{2\Gamma^2|\chi|^2}\sinh(2s),\label{Eq:HighSqzBad}
\ee
where $\chi_I$ is the imaginary part of the mechanical susceptibility. In this high squeezing limit, the force PSD only increases with more squeezing, at a given frequency. Reaching this limit, or even reaching the DQL, at frequencies which are of the order of multiples of $\Gamma$ away from resonance requires an extremely large amount of quadrature squeezing, as discussed in the next section. 

\section{Tuning the DQL saturation frequency away from resonance}
\label{Sect:EffResShift}
As mentioned in the last section, squeezed light cannot improve the force PSD at the mechanical resonance frequency. This is due to the SQL already reaching the DQL on resonance. However, as can be seen in the inset of Fig.~\ref{Fig:Bounds}, the SqzL does reach the DQL but at a different frequency than the SQL. Thus, squeezed light can be used to shift the frequency at which the force PSD is at the DQL, changing where the force uncertainty is minimized. In this way, we show a method to shift this most sensitive, but narrow band, region to a more desirable frequency using only the optical field that is already being used to interrogate the system. Thus effectively acting as a tunable optomechanical force sensor.

Referring back to Eq.~\eqref{Eq:SpectrumAroundNu}, the power optimized frequency, $\nu$, is the frequency at which the coopertivity is optimized such that the force PSD reaches the limit given in Eq.~\eqref{Eqn:SqzL}. Furthermore, as we have shown, the frequency at which the SqzL is at the DQL is different than that of the SQL, see the inset in Fig.~\ref{Fig:Bounds}. We also know that the force PSD limit when using squeezed states is dependent on the squeezing angle as it can be at the SqzL when $\sin(\theta)=\pm1$ and the SQL when $\sin(\theta)=0$. Let us therefore denote the power optimized frequency at which the force PSD reaches the DQL as $\nu^*$. Setting Eq.~\eqref{Eqn:SqzL} equal to the DQL, see App.~\ref{App:nuStarShiftMath}, we find that the conditions to operate at $\nu^*$ occur for a squeezing angle of
\be
\sin(\theta)=\mp\frac{Q\left(1-\frac{\nu^{*2}}{\Omega^2}\right)}{\frac{\nu^*}{\Omega}\sinh(2s)}.\label{Eqn.EffMechResShift_SQZangle}
\ee
The power optimized frequency can be shifted to higher and lower frequencies around resonance, depending on the squeezing angle. The shift is continuous and contained within the normalized frequency range
\be
\frac{\nu^*}{\Omega}=\sqrt{1+\frac{\sinh^2(2s)}{4Q^2}}\pm\frac{\sinh(2s)}{2Q},\label{Eqn:EffMechResShift}
\ee
as shown in Fig.~\ref{Fig:ResShift} for $s=1$. The frequency range that saturates the DQL is slightly asymmetric and the frequency difference between the two maximum shifts is
\be
\delta\nu^*=\Gamma\sinh(2s).
\ee
This represents the total frequency range over which a sensor can be made to reach the fundamental sensitivity limit.

\begin{figure}
\includegraphics{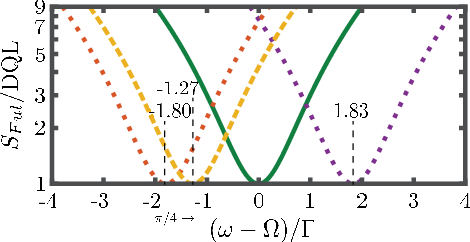}
\caption{The frequency at which the force PSD reaches the DQL can be shifted using squeezed light. The frequency shift with respect to resonance, normalized to $\Gamma$, is shown in the bad cavity regime, $\Omega\ll\kappa$, for a force PSD normalized by the DQL. Here, we show the range of the shift for a squeezed state with $s=1$, red and purple dotted lines, and how a $\pi/4$ rotation of the squeezing angle, yellow dashed line, can move the frequency at which the force PSD is at the DQL. The unshifted force PSD is shown by the green solid line. \label{Fig:ResShift}}
\end{figure}

\begin{figure}
\includegraphics{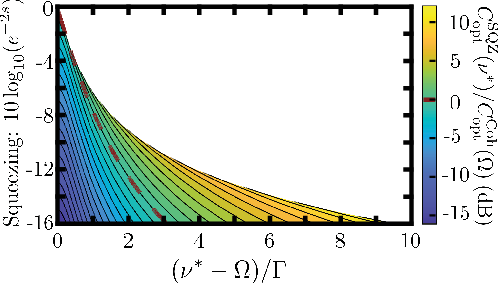}
\caption{Ratio of the optimal coopertivity using squeezed light to reach the DQL to the optimal coopertivity of a coherent state at the mechanical resonance, which has a force PSD at the DQL, as a function of the normalized frequency shift and the magnitude of squeezing. The plot only shows the positive frequency shift as the negative shift has a very similar, but not equal, ratio. The dark red dashed line marks where the ratio is one and the shifted DQL saturation frequency requires as much power using squeezed light as the one needed to saturate the DQL at the mechanical resonance using a classical coherent state. The black contour lines are the 1 dB increments in the ratio of optical powers. As the squeezing increases, the range of frequencies that can reach the DQL increases. The optical power needed to optimize the force PSD is dependent on the magnitude of squeezing as well as the size of the shift.\label{Fig:ResShiftCost}}
\end{figure}

In the bad cavity regime, where the resonance and analysis frequencies are well within the cavity and therefore
\be
\frac{1+\wk^2}{1+\nu^2_\frac{\kappa}{2}}\approx1,
\ee
shifting $\nu^*$ is equivalent to shifting the mechanical resonance as it relates to the force PSD. Within a scaling factor, the shifted force PSD is the same as a force PSD for a sensor with a mechanical resonance at the optimization frequency, 
\beawo
&&\nu_\Omega^{*-1}S_{Ful}(\Omega,\wo,Q,\sin(\theta)\sinh(2s))\notag\\
&&\quad\qquad\qquad=S_{Ful}(\Omega\to\nu^*,\wo\to\w_{\nu^*},\nu^*_\Omega Q,0).\notag\\
\eeawo
As shown in App.~\ref{App:EquivEffRes}, this effect can be treated as an effective mechanical frequency shift to $\nu^*$, including changes to $Q=\frac{\Omega}{\Gamma}\to\frac{\nu^*}{\Gamma}$. The final argument in $S_{Ful}$ is the squeezing of the input state. For the right hand side the squeezing is of a state that reaches the SQL such as a coherent state with no squeezing, $s=0$, or an amplitude (difference) squeezed state or a phase (difference) squeezed state for $\sin(\theta)=0$. The scaling between the left and right hand sides is only required because the unitless $S_{Ful}$ is defined in terms of the original resonance, $\Omega$, and the scaling factor changes the coefficient to $\nu^*$. Thus, there is no difference in the force PSD between our shifted resonance PSD and one with a mechanical resonance at that frequency, in the bad cavity regime. When outside the bad cavity regime, the DQL saturation frequency is the same  but the force PSD is not an effective resonance shift due to the difference in noise power at analysis frequencies, $\omega$, away from the power optimized frequency, $\nu^*$.

As a final point, we wish to emphasize that the susceptibility of the membrane does not change. This is important when we consider the optimal coopertivity as the optical power requirements to reach the DQL will change with $\nu^*$. Expanding out the mechanical susceptibility and optical quadrature noise contributions from Eqs.~\eqref{Eqns:coopertivities},
\be
C_\text{opt}(\nu)\!\!\propto\!\!\!\!\sqrt{\underbrace{[Q^2(1-\nu_\Omega^2)^2+\nu_\Omega^2]}_\text{Mechanical}\underbrace{\frac{\cosh(2s)-\cos(\theta)\sinh(2s)}{\cosh(2s)+\cos(\theta)\sinh(2s)}}_\text{Optical Field}},\label{Eq:CoptMechAndOpticalExpand}
\ee
we can see that the optimal coopertivity depends on the mechanical properties of the membrane and the input optical field. First examining the mechanical contribution to the optimal coopertivity; operating on resonance, $\nu_\Omega=1$, minimizes the optimal power required, for most practical $Q$ factors. Shifting the power optimized frequency, $\nu$, away from resonance, therefore, increases the power requirements. 

From the optical contribution, the squeezing angle for the minimum force PSD depends on the power optimized frequency, $\nu^*$, as shown in Eq.~\eqref{Eqn.EffMechResShift_SQZangle}. At the mechanical resonance the squeezing angle is such that the phase (difference) is squeezed in order to reach the DQL. Here, the squeezed state coopertivity has a reduction in power requirements compared to coherent states, see Sec.~\ref{SubSect:SensitivityLimits}. Shifting the DQL saturation frequency, $\nu^*$, away from resonance requires rotating the squeezing angle up until $\cos(\theta)=0$ at the furthest point. At the maximum shift, the power requirements to reach the optimal coopertivity using squeezed light are no longer reduced and are the same as when using a classical coherent state at this power optimized frequency. 

Thus, shifting the DQL saturation frequency away from resonance increases the optical power requirements, as shown in Fig.~\ref{Fig:ResShiftCost}, both from the mechanical and optical contributions of Eq.~\eqref{Eq:CoptMechAndOpticalExpand}. The dark red dashed line in Fig.~\ref{Fig:ResShiftCost} denotes when the power required to reach the DQL at the shifted frequency is the same as the optical power required for a coherent state at the resonance frequency. This crossover frequency moves farther from resonance as squeezing increases primarily due to the reduced power requirements of using phase (difference) squeezed light, $e^{-2s}$, but also from the increased range of DQL saturation frequencies. A larger range means the squeezing angle rotates less for a given frequency and therefore retains more of the power reduction of phase (difference) squeezing for a given frequency change from resonance.

\section{Conclusion}
Squeezed light is known to enhance the off-resonance sensitivity of optomechanical force sensors. Here, we show another advantage of squeezed light, shifting the most sensitive frequency for force sensing away from the mechanical resonance frequency by several linewidths while operating at the fundamental sensitivity bound given by the DQL. For optomechincal sensing techniques that drive the membrane, or cantilever, at the mechanical resonance frequency and analyze frequencies away from resonance, such as in atomic force microscopy, this may be a path for quantum enabled improved sensing. 

For other pseudo-monochromatic signals, our technique using squeezed light allows an optomechanical force sensor to be optimized to a narrowband signal without modifying the membrane properties of the experimental apparatus. In the bad cavity regime, this shift acts as an effective resonance shift, including changes to the $Q$ factor, while keeping the mechanical decay rate the same. Physical methods, such as adding strain to the membrane, can shift the resonance frequency over a large range but can also change the decay rate or create non-linear responses to applied signals. Thus, using our technique, a single device built around a membrane with a high mechanical decay rate can be used to sense a variety of signal frequencies without degradation of its mechanical properties or large changes in calibration. 

On resonance, the power required to reach the DQL is reduced when using squeezed light instead of classical light. For small fine tuning, the power requirements still reduced but increase the farther the DQL saturation frequency is from resonance. Larger shifts are possible and will require additional optical power as compared to a system on resonance at that frequency probed with classical light.

\section*{Acknowledgments}
This work has been coauthored by an employee of UT-Battelle, LLC, under Contract No. DE-AC05-00OR22725 with the U.S. Department of Energy (DOE). The publisher acknowledges the U.S. Government license to provide public access under the DOE Public Access Plan~\cite{DOE_ACK}. This research was supported by the Office of the Director of National Intelligence (ODNI) and by the U.S. DOE Office of Science, High  Energy  Physics,  QuantISED  program  (FWP ERKAP63). T.S.W. was supported by an appointment to the Intelligence Community Postdoctoral Research Fellowship Program at Oak Ridge National Lab administered by Oak Ridge Institute for Science and Education (ORISE) through an interagency agreement between the U.S. Department of Energy.

\bibliography{internalbib} 

\appendix

\section{Quadrature Noise}\label{App:QuadNoise}
Here we describe the spectral noise power of the quadratures for the optical coherent and squeezed states considered in this paper. The optical field quadrature noise spectra are assumed to be spectrally flat such that we can treat them as constants. The classical coherent state is a Gaussian state that saturates the Heisenberg uncertainty relation, $S_{YY}S_{XX}\ge\frac{1}{4}$, such that each quadrature has the same spectral noise power,
\be
S_{YY}^\text{coh}=S_{XX}^\text{coh}=1/2,
\ee
and there is no correlation between quadratures, ${S_{XY}^\text{coh}=0}$. If one quadrature noise power is squeezed at the expense of the other, while still keeping a minimum uncertainty Gaussian state, the state is a SMSS with spectral noise powers,
\bea
S_{YY}^\text{SMSS}&=&S_{YY}^\text{coh}\left[\cosh(2s)+\cos(\theta)\sinh(2s)\right]\\
S_{XX}^\text{SMSS}&=&S_{XX}^\text{coh}\left[\cosh(2s)-\cos(\theta)\sinh(2s)\right]\\
S_{XY}^\text{SMSS}&=&-\frac{1}{2}\sin(\theta)\sinh(2s),\label{Eq:SMSSCrossCor}
\eea
where $s$ is the squeezing parameter that sets the amount of squeezing and the angle $\theta$ sets which quadrature is squeezed. This can introduce correlations between the quadratures depending on the squeezing angle, see Eq.~\eqref{Eq:SMSSCrossCor}. If two modes of light are squeezed together, which entangles and reduces the spectral noise of the difference between the quadratures, the TMSS is created with spectral noise powers,
\bea
S_{Y_-Y_-}^\text{TMSS}&=&S_{Y_-Y_-}^\text{coh}\left[\cosh(2s)-\cos(\theta)\sinh(2s)\right]\\
S_{X_-X_-}^\text{TMSS}&=&S_{X_-X_-}^\text{coh}\left[\cosh(2s)+\cos(\theta)\sinh(2s)\right]\\
S_{X_1Y_2}^\text{TMSS}&=&-\frac{1}{2}\sin(\theta)\sinh(2s),
\eea
where
\be
S_{Y_-Y_-}^\text{coh}=S_{X_-X_-}^\text{coh}=2S_{YY}^\text{coh}
\ee
since uncorrelated noise adds in quadrature. While the combination of the quadratures can have reduced noise, the spectral noise power of a single mode of the TMSS is always increased,
\be
S_{YY}^\text{TMSS}=S_{XX}^\text{TMSS}=S_{YY}^\text{coh}\cosh(2s);\qquad
S_{XY}^\text{TMSS}=0
\ee
and is the same as that of a thermal state. This is to be expected given that the two modes are entangled and the properties of a single mode are obtained by tracing over the other mode.

As was stated in the main text, the difference detection for the dual cavity leads to a sign difference between the SMSS and the TMSS force PSD's. This comes from the sign of the cross terms,
\bea
\hat X_-\hat Y_-&=&\left(\hat X_1-\hat X_2\right)\left(\hat Y_1-\hat Y_2\right)\\
&=&\hat X_1\hat Y_1+\hat X_2\hat Y_2\underbrace{-\hat X_1\hat Y_2-\hat X_2\hat Y_1}_\text{cross terms},
\eea
as they are the only terms with correlations. If the cross term in Eq.~\eqref{eqn:RawDualForcePSD} had been written in terms of the difference quadratures, $S_{X_-Y_-}$, instead of the individual beam quadratures, $S_{X_1,Y_2}$, it would have been positive like the single cavity cross terms.

\section{Shifting of the DQL Saturation Frequency}
\label{App:nuStarShiftMath}
In order to find the frequency at which the force PSD can reach the DQL, we first set the force PSD limit, Eq.~\eqref{Eqn:SqzL}, equal to the DQL,
\beawo
S_{Ful}^{C_\text{opt}}&=&\frac{\sqrt{1+\sinh^2(\theta)\sinh^2(2s)}}{2\Gamma|\chi|}\notag\\
&&\quad\pm\frac{1}{2}\frac{\Gamma\chi_R}{\Gamma^2|\chi|^2}\sin(\theta)\sinh(2s)L:=\frac{\omega}{2\Omega}.
\eeawo
We then solve for the squeezing angle at which the equality holds true,
\beawo
&&\frac{\omega^2}{\Omega^2}\sinh^2(2s)\sin^2(\theta)\pm2\frac{\omega}{\Omega}Q\left(1-\frac{\omega^2}{\Omega^2}\right)\sinh(2s)\sin(\theta)\notag\\
&&+Q^2\left(1-\frac{\omega^2}{\Omega^2}\right)^2=0.
\eeawo
Thus, the DQL saturation frequency can be shifted via a squeezing angle of
\be
\sin(\theta)=\mp\frac{Q\left(1-\frac{\nu^{*2}}{\Omega^2}\right)}{\frac{\nu^*}{\Omega}\sinh(2s)},\label{Eqn.EffMechResShift_SQZangle_APP}
\ee
where we have $\omega\to\nu^*$ for consistency with Eq.~\eqref{Eqn.EffMechResShift_SQZangle} the main text. The maximum and minimum frequency shift, at $\sin(\theta)=\pm1$, of a positive resonance frequency is given by
\be
\frac{\nu^*}{\Omega}=\sqrt{1+\frac{\sinh^2(2s)}{4Q^2}}\pm\frac{\sinh(2s)}{2Q},
\ee
which is Eq.~\eqref{Eqn:EffMechResShift} in the main text and is obtained by solving Eq.~\eqref{Eqn.EffMechResShift_SQZangle_APP} for $\frac{\nu^*}{\Omega}$.

\section{Equivalence of the Effective Resonance Shift to an Actual Resonance Shift}
\label{App:EquivEffRes}

Using Eq.~\eqref{Eq:SpectrumAroundNu} from the main text in the bad cavity regime, we can show that the power optimized frequency at which the optomechanical sensor reaches the DQL, $\nu^*$, has the same force PSD as a mechanical resonator with that resonance frequency. This effectively shifts the mechanical resonance of a device operating at the DQL. Optimizing the coopertivity at resonance, effective or actual, and normalizing the spectrum by the minimum value, we can show that 
\beawo
&&\frac{S_{Ful}(\Omega,\wo,Q,\sin(\theta)\sinh(2s)=\mp\frac{Q(1-\nu_\Omega^{*2})}{\nu_\Omega^{*2}})}{\nu^*_\Omega/2}\notag\\
&&=\frac{S_{Ful}(\Omega\to\nu^*,\wo\to\w_{\nu^*},Q\to Q',\sin(\theta)\sinh(2s)=0)}{1/2},\notag\\\label{Eqn:EquivalenceStart}
\eeawo
by keeping $Q'$ as a free parameter, as it depends on the resonance frequency, and finding a solution for it such that it is independent of the analysis frequency, $\w$. Showing that Eq.~\eqref{Eqn:EquivalenceStart} is true independent of the optical state properties as well and only depending on $\nu^*$ means that only the resonance frequency is effectively shifted and no other properties of the membrane, effective or otherwise, are changed.

Starting with
\beawo
&&\left\{\frac{1+\wk^2}{1+\nu^{*2}_\frac{\kappa}{2}}\Big[Q'^{2}(1-\w_{\nu^*}^2)^2+\w_{\nu^*}^2\Big]+\frac{1+\nu^{*2}_\frac{\kappa}{2}}{1+\wk^2}\right\}\frac{1}{4}\notag\\
&=&\left\{\frac{1+\wk^2}{1+\nu^{*2}_\frac{\kappa}{2}}\frac{Q^{2}(1-\wo^2)^2+\wo^2}{Q^{2}(1-\nu_\Omega^{*2})^2+\nu_\Omega^{*2}}+\frac{1+\nu^{*2}_\frac{\kappa}{2}}{1+\wk^2}\right\}\notag\\
&&\qquad\qquad\qquad\qquad\times\frac{Q^{2}(1-\nu_\Omega^{*2})^2+\nu_\Omega^{*2}}{4\nu_\Omega^{*2}}\notag\\
&&-\frac{Q^2(1-\wo^2)(1-\nu_\Omega^{*2})}{2\nu^*_\Omega}
\eeawo
and simplifying to
\beawo
&&Q'^2(1-\w_{\nu^*}^{2})^2=\notag\\
&&\quad\nu_\Omega^{*2}Q^2\left[\frac{1+\nu^{*2}_\frac{\kappa}{2}}{1+\wk^2}-\w_{\nu^*}^2+\frac{1}{\nu_\Omega^{*2}}\left(1-\frac{1+\wk^2}{1+\nu^{*2}_\frac{\kappa}{2}}\right)\right]^2,\notag\\
\eeawo
we can see that in the general case there is a complicated relationship dependent on the analysis frequency, $\omega$, between $Q'$ and $Q$ such that there is not an equivalence between $\nu^*$ and a change of resonance frequency.  The force PSD is still able to reach the DQL at $\nu^*$, but it does not have the same spectrum as a device with $\nu^*$ as the resonance frequency. However, in the bad cavity regime, $\wk,\nu^*_\frac{\kappa}{2}\to0$, we have
\be
Q'^2(1-\w_{\nu^*}^2)^2=\nu_\Omega^{*2}Q^2(1-\w_{\nu^*}^2)^2
\ee
and we can see that setting $Q'=\nu^*_\Omega Q=\frac{\nu^*}{\Omega}\cdot\frac{\Omega}{\Gamma}=\frac{\nu^*}{\Gamma}$ corresponds to an effective mechanical resonance shift of $\Omega\to\nu^*$ for the force PSD.

\section{Independence of Dual Cavity Hamiltonian to Phase Different between Modes}
\label{App:TwoModesLinHamiltonian}
The phase between the two modes in the dual cavity should not affect the force PSD as the full Hamiltonian is a function of the coupling between the membrane position and the number of photons. Only in the bright limit is it that the amplitude is coupled to the position quadrature of the mechanical resonator. We can verify that there is a lack of phase dependence by calculating the linear Hamiltonian from the full Hamiltonian. Adding steady state driving terms as done in~\cite{Book_Bowen2016},
\beawo
\frac{\hat H_\text{Dual}}{\hbar}&=&\Delta_1\hat a_1^\dagger\hat a_1^{}+\Delta_2\hat a_2^\dagger\hat a_2^{}+\Omega\hat b_{}^\dagger\hat b\notag\\
&&+\left(g_0^{(1)}\hat a_1^\dagger\hat a_1^{}-g_0^{(2)}\hat a_2^\dagger\hat a_2^{}\right)\left(\hat b^\dagger_{}+\hat b\right)\notag\\
&&+\epsilon_1\hat a_1^\dagger+\epsilon_1^*\hat a_1^{}+\epsilon_2\hat a_2^\dagger+\epsilon_2^*\hat a_2^{},
\eeawo
where $\hat a_i$ is the ladder operator for the field of the $i$-th mode, $\hat b$ is the ladder operator for the vibrational modes of the membrane, and $\epsilon_i$ is the steady state drive for each field. The driving strength terms, $\epsilon_i$, are kept complex to show the lack of phase dependence of the dual cavity Hamiltonian in the main text. We linearize the Hamiltonian by writing the operators as
\bea
\hat a_i&\to&\hat a_i+\alpha_i\\
\hat b&\to&\hat b+\beta
\eea
to separate the mean, steady state terms from the quantum fluctuations. The Hamiltonian can now be written as
\beawo
\frac{\hat H_\text{Dual}}{\hbar}&=&\Big[\Delta_1|\alpha_1|^2+\Delta_2|\alpha_2|^2+\Omega|\beta|^2\notag\\
&&+\left(g_0^{(1)}|\alpha_1|^2-g_0^{(2)}|\alpha_2|^2\right)\left(\beta+\beta^*\right)\notag\\
&&+\epsilon^{}_1\alpha_1^*+\epsilon_1^*\alpha_1^{}+\epsilon_2^{}\alpha_2^*+\epsilon_2^*\alpha_2^{}\Big]\notag\\
&&+\hat a_1^\dagger\hat a_1^{}\left[\Delta_1+g_0^{(1)}\left(\hat b^\dagger+\hat b+\beta+\beta^*\right)\right]\notag\\
&&+\hat a_2^\dagger\hat a_2^{}\left[\Delta_2-g_0^{(2)}\left(\hat b^\dagger+\hat b+\beta+\beta^*\right)\right]\notag\\
&&+\hat a_1^\dagger\alpha_1^{}\left[\Delta_1+g_0^{(1)}\left(\hat b^\dagger+\hat b+\beta+\beta^*\right)+\frac{\epsilon_1^{}}{\alpha_1^{}}\right]\notag\\
&&+\hat a_1^{}\alpha_1^*\left[\Delta_1+g_0^{(1)}\left(\hat b^\dagger+\hat b+\beta+\beta^*\right)+\frac{\epsilon_1^*}{\alpha_1^*}\right]\notag\\
&&+\hat a_2^\dagger\alpha_2^{}\left[\Delta_2-g_0^{(2)}\left(\hat b^\dagger+\hat b+\beta+\beta^*\right)+\frac{\epsilon_2^{}}{\alpha_2^{}}\right]\notag\\
&&+\hat a_2^{}\alpha_2^*\left[\Delta_2-g_0^{(2)}\left(\hat b^\dagger+\hat b+\beta+\beta^*\right)+\frac{\epsilon_2^*}{\alpha_2^*}\right]\notag\\
&&+\Omega\left(\hat b^\dagger\hat b+\hat b^\dagger\beta+\hat b\beta^*\right)\notag\\
&&+\left(g_0^{(1)}|\alpha_1|^2-g_0^{(2)}|\alpha_2|^2\right)\left(\hat b^\dagger+\hat b\right).
\eeawo
The steady state drive can then be removed by setting the driving strengths added to the Hamiltonian to
\be
\epsilon_i=-\alpha_i\left[\Delta_i-(-1)^ig_0^{(i)}\left(\beta^*+\beta\right)\right].
\ee
The detuning of the optical field to the cavity is changed in the steady state to
\bea
\Delta_1&\to&\Delta_1-g_0^{(1)}(\beta+\beta^*)\\
\Delta_2&\to&\Delta_2+g_0^{(2)}(\beta+\beta^*),
\eea
as the membrane mean position is shifted by the radiation pressure of the field. For the remaining $\beta$ dependent terms, we can assume $\beta$ is real and use the steady state solution where
\be
\beta=\beta^*=-\left(g_0^{(1)}|\alpha_1|^2-g_0^{(2)}|\alpha_2|^2\right)/\Omega.
\ee
Finally, we ignore the scalar terms as they do not affect the dynamics of the observables in the quantum Langevin equations and ignore the $g_0^{(i)}\hat a_i^\dagger\hat a_i(\hat b^\dagger+\hat b)$ terms as, in the bright limit, they are small due to most photons being taken into account in the displacement of the optical fields. The linear Hamiltonian is then
\beawo
\frac{\hat H_\text{Dual}^\text{lin}}{\hbar}&=&\Delta_1\hat a_1^\dagger\hat a_1^{}+\Delta_2\hat a_2^\dagger\hat a_2^{}+\Omega\hat b_{}^\dagger\hat b\notag\\
&&+\Big[g_0^{(1)}\left(\hat a_1^\dagger\alpha_1^{}+\hat a_1^{}\alpha_1^*\right)\notag\\
&&\quad-g_0^{(2)}\left(\hat a_2^\dagger\alpha_2^{}+\hat a_2^{}\alpha_2^*\right)\Big]\left(\hat b^\dagger_{}+\hat b\right).
\eeawo 
We can see that there are no cross terms between the two optical modes and that both optical modes in the linear Hamiltonian interact with the membrane through the amplitude quadrature, defined as the quadrature along the direction of displacement. Thus we recover Eq.~\eqref{Eq:DualLinHamil} as expected.

\end{document}